\documentclass[aps,prl,reprint,superscriptaddress]{revtex4-2}

\usepackage{physics}
\usepackage{amsfonts}
\usepackage{graphicx}
\usepackage{verbatim}
\usepackage{xcolor}
\usepackage{soul}
\usepackage{mathtools}

\SetSymbolFont{largesymbols}{bold}{OMX}{txex}{b}{n}
\usepackage{bm}

\begin{document}

\title{Higher-order explicit symplectic integrators for weak-strong beam-beam simulations}

\author{Joseph P. Devlin}
\email{Contact author: jpd285@cornell.edu}
\affiliation{Department of Physics, Cornell University, Ithaca, New York 14853, USA}
\author{Georg H. Hoffstaetter}
\affiliation{Department of Physics, Cornell University, Ithaca, New York 14853, USA}
\affiliation{Brookhaven National Laboratory, Upton, New York 11973, USA}

\date{December 15, 2026}

\begin{abstract}
The beam-beam interaction is a significant dynamical effect in colliders and its modeling and simulation are therefore of great interest. While strong-strong models are more accurate, weak-strong models are often good enough and they significantly reduce the computer time required for many-turn tracking simulations. In this Letter, we construct explicit symplectic integrators for weak-strong beam-beam simulations which rely on a change of independent variable to simplify the Hamiltonian. These methods can be used with higher-order integration schemes and extended to include radiation and semiclassical spin motion. We use the connection between our methods and traditional symplectic approximations to explain some interesting features of the latter.
\end{abstract}

\maketitle

\emph{Introduction.} 
The electromagnetic interaction between opposing beams in a collider (the beam-beam force) greatly alters the particle motion in circular machines and is often the ultimate limit for performance~\cite{Chao}. The inclusion of a reliable model for the beam-beam force is therefore essential for collider simulations. The most accurate choice is a strong-strong model where both beams are perturbed by the interaction and the electromagnetic field is updated based on the evolving beam distributions. However, these models are usually too expensive to be feasible for many-turn tracking simulations. Therefore, one often uses a weak-strong model in which the tracked (weak) beam feels the beam-beam force but the opposing (strong) beam does not and maintains an unperturbed distribution. 

In a weak-strong model, the beam-beam interaction is an external electromagnetic force and hence the motion of particles in the weak beam is described by a single-particle Hamiltonian (in the absence of radiation). Although the exact (symplectic) flow of the Hamiltonian is usually not known, many-turn tracking simulations benefit from the use of a symplectic approximation of the exact flow, i.e., a symplectic integrator. However, while there are symplectic approximations for the weak-strong beam-beam model (most notably the synchro-beam mapping of Hirata, Moshammer, and Ruggiero~\cite{Hirata}), they are not formulated as symplectic integration of a Hamiltonian derived from first principles. Hence, these approximations are not as amenable to rigorous error analysis or higher-order extensions as standard symplectic integrators. In this Letter, we develop alternative symplectic approximations by instead applying symplectic integration to the Hamiltonian after a change of independent variable. It turns out that our (second-order) methods are closely related to the synchro-beam mapping.

\begin{figure}
\centering
\includegraphics{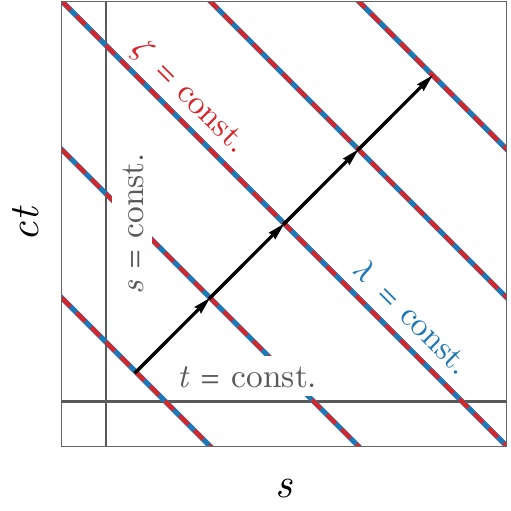}
\caption{\label{fig:lightfront}Crossing of strong-beam slices with different independent variables. The solid blue lines indicate constant-density surfaces (slices) and the dashed red lines indicate fixed-$\zeta$ planes. The arrows indicate the direction of integration with independent variable $\zeta$.}
\end{figure}

This Letter is organized as follows. We will begin by constructing the weak-strong beam-beam model and presenting its Hamiltonian with the arc length $s$ as the independent variable. This Hamiltonian is fairly complicated and the physical motivation for this complexity is that each particle crosses the ``slices" (surfaces of constant longitudinal density $\lambda$) of the strong beam at different times $t$. This concept is illustrated in Fig.~\ref{fig:lightfront}. The same problem exists with time as the independent variable because the crossings will then occur for different values of $s$. However, in the ultrarelativistic limit, the crossings are entirely determined by the combination ${s+ct}$. Therefore, we define a new independent variable ${\zeta=(s+ct)/2}$ and show that the corresponding Hamiltonian is much simpler. The remainder of the Letter is devoted to constructing symplectic approximations using this simplified Hamiltonian. In particular, as the rest of the accelerator is integrated with independent variable $s$, we must construct symplectic transformations between fixed-$s$ and fixed-$\zeta$ planes.

\emph{Hamiltonian with the independent variable $s$.}
We now state explicitly some approximations used in weak-strong beam-beam calculations. First, we assume that the strong beam is described by a static charge distribution and corresponding electrostatic potential $\Phi$ in its rest frame, which is only approximately true for beams with any velocity spread. Second, we assume that the strong beam is ultrarelativistic with Lorentz factor ${\gamma_s \gg 1}$ and we approximate its rest frame as moving with longitudinal velocity $-c$ relative to the laboratory frame. Together, these assumptions imply that, in the laboratory frame, the electromagnetic field of the strong beam is described by a scalar potential $\gamma_s\Phi$ and longitudinal vector potential ${-\gamma_s\Phi/c}$ (for future equations, we take ${c=1}$).

A Hamiltonian treatment of the problem requires a set of canonical coordinates. We will use the basis ${(\vec{e}_x,\vec{e}_y,\vec{e}_s)}$, where $\vec{e}_x$ is horizontal, $\vec{e}_y$ is vertical, and $\vec{e}_s$ is longitudinal. We assume that the reference curve (i.e., the curve defining the origin of the transverse offsets $x$ and $y$) is a straight line in the interaction region. The coordinate $s$ measures the distance along this curve and it will be used as our independent variable. The momenta conjugate to $x$ and $y$ are normalized by the reference momentum $P_0$ and include the vector potential:
\begin{equation}
p_{x,y}=\frac{m\gamma \beta_{x,y}+q A_{x,y}}{P_0}.
\end{equation}
Other reference quantities include the mass $m$, charge $q$, energy $E_0$, and speed $\beta_0$. For the longitudinal coordinates, we use ${z=s/\beta_0-t}$ and ${p_z=(E-E_0)/P_0}$, where $E$ is the total energy including the scalar potential~\cite[\S2.2]{Wolski}. We assume that the weak beam is also ultrarelativistic and set ${\beta_0=1}$ wherever possible. In this case, the longitudinal coordinate becomes ${z=s-t}$ and its conjugate momentum $p_z$ reduces to the relative momentum deviation $\delta=(P-P_0)/P_0$ for ${\Phi=0}$. The Hamiltonian for the weak-strong beam-beam interaction is then
\begin{equation}
\label{eq:s-Hamiltonian}
H=-\sqrt{\qty(1+p_z-\phi)^2-p_x^2-p_y^2}+1+p_z+\phi,
\end{equation}
where $\phi=\gamma_sq\Phi/P_0$. We have omitted a term of order $\gamma_0^{-2}$ and any transverse vector potential. These terms can be included, but they clutter the notation (and the former is beyond the ultrarelativistic approximation).

We would now like to apply a symplectic integrator to Eq.~\eqref{eq:s-Hamiltonian}. The most widely used symplectic integrators in accelerator physics are splitting methods, which are applicable when the Hamiltonian can be written as a finite sum of Hamiltonians with exactly solvable flows~\cite[\S11.3]{Yellow}. These methods are explicit in that they provide the final coordinates as explicit functions of the initial coordinates whereas implicit methods only give a set of relations between the initial and final coordinates. Due to the presence of $\phi$ under the square root, such a decomposition of the Hamiltonian in Eq.~\eqref{eq:s-Hamiltonian} is not possible unless the strong beam's distribution is very simple (i.e., much simpler than a Gaussian). The same difficulty arises when using the laboratory time as the independent variable. It is possible to apply an implicit symplectic integrator to Eq.~\eqref{eq:s-Hamiltonian}, but these methods tend to be significantly more computationally expensive than their explicit counterparts~\cite{Implicit}. Therefore, we pursue a different approach, namely transforming the Hamiltonian into a simpler form.

\emph{Transformation of the independent variable.} Canonical transformations of the coordinates and momenta are routinely applied to Hamiltonian systems. However, these are not the only transformations which preserve the Hamiltonian nature of the motion. For example, they exclude changes to the independent variable, which turn out to be useful for our problem. To understand these transformations, it is helpful to move to extended phase space so that the coordinates, the momenta, and the independent variable are all treated equally. In extended phase space, instead of using a Hamiltonian $H$ to generate the evolution of ${(x,p_x,y,p_y,z,p_z)}$ as a function of $s$, we use an extended Hamiltonian $\tilde{H}$ to generate the evolution of ${(x,p_x,y,p_y,z,p_z,s,p_s)}$ as a function of a new parameter $\eta$. The simplest choice is to set ${\dv*{s}{\eta}=1}$ and define the initial conditions such that ${s=\eta}$. In this case, the extended Hamiltonian is ${\tilde{H}=H+p_s}$. The momentum conjugate to $s$ is ${p_s=-H}$, and so $\tilde{H}$ vanishes along physical trajectories~\cite{Struckmeier}. 

We can now change the independent variable using canonical transformations in extended phase space. For our new independent variable, we choose ${\zeta=s-z/2}$. The derivative $\dv*{\zeta}{t}$ is strictly positive for physical velocities, so there is no issue in using $\zeta$ as the independent variable. The transformation is effected by a mixed-variable generating function depending on the old coordinates and the new momenta:
\begin{equation}
F_2=xP_X+yP_Y+zP_Z+\qty(s-\frac{z}{2})P_\zeta.
\end{equation}
Consequently, the new coordinates and momenta are
\begin{subequations}\label{eq:new-coordinates-and-momenta}
\begin{align}
\label{eq:new-coordinates}
(X,Y,Z,\zeta)&=\qty(x,y,z,s-\frac{z}{2}),
\\
\label{eq:new-momenta}
(P_X,P_Y,P_Z,P_\zeta)&=\qty(p_x,p_y,p_z-\frac{H}{2},-H).
\end{align}
\end{subequations}
Interestingly, this transformation has other physical applications: $Z$ and $\zeta$ are essentially the light-cone coordinates used in light-front quantization of quantum field theories~\cite{Dirac,Miller}. 

We would now like to return to normal phase space with independent variable $\zeta$ and Hamiltonian $K$. As $F_2$ is independent of $\eta$, the new extended Hamiltonian is ${\tilde{K}=\tilde{H}}$. Hence, we must solve for ${K=-P_\zeta}$ with the condition ${\tilde{K}=0}$~\cite[\S3.1]{Yellow}. The result is
\begin{equation}
\label{eq:zeta-Hamiltonian}
K=\frac{P_X^2+P_Y^2}{2(1+P_Z)}+2\phi.
\end{equation}
This Hamiltonian describes the exact same dynamics as Eq.~\eqref{eq:s-Hamiltonian} except with a new longitudinal momentum and a new independent variable. It is of interest to note that the new longitudinal momentum $P_Z$ is always related to the relative momentum deviation $\delta$ by
\begin{equation}
\delta=P_Z+\frac{P_X^2+P_Y^2}{4(1+P_Z)}.
\end{equation}
This is in contrast to the old longitudinal momentum $p_z$ whose relation to $\delta$ depends on the local value of $\phi$.

\emph{Construction of symplectic integrators.}
The Hamiltonian of Eq.~\eqref{eq:zeta-Hamiltonian} is much simpler than that of Eq.~\eqref{eq:s-Hamiltonian}, but we do not want to use $\zeta$ as the independent variable for the entire ring. Rather, we would like to arrive at the interaction region on a fixed-$s$ plane, transform to a fixed-$\zeta$ plane, integrate the beam-beam interaction with $\zeta$ as the independent variable, and transform back to a fixed-$s$ plane at the end. Symplecticity of the middle step is guaranteed when a symplectic integrator is applied to Eq.~\eqref{eq:zeta-Hamiltonian}. Therefore, this entire algorithm is symplectic if the transformations between planes are symplectic. To prove their symplecticity, we consider the action $S$, given by
\begin{equation}
S=\int\qty(p_x\dd{x}+p_y\dd{y}+p_z\dd{z}-H\dd{s}).
\end{equation}
When the endpoints of a trajectory connecting points $a$ and $b$ are varied, the differential of the action is~\cite[\S43]{LL-Mechanics}
\begin{widetext}
\begin{equation}
\dd{S}=p_x^{(b)}\dd{x^{(b)}}+p_y^{(b)}\dd{y^{(b)}}+p_z^{(b)}\dd{z^{(b)}}-H^{(b)}\dd{s^{(b)}}-p_x^{(a)}\dd{x^{(a)}}-p_y^{(a)}\dd{y^{(a)}}-p_z^{(a)}\dd{z^{(a)}}+H^{(a)}\dd{s^{(a)}}.
\end{equation}
If point $a$ is taken to be a fixed-$s$ plane and point $b$ is taken to be a fixed-$\zeta$ plane, then ${\mathrm{d}s^{(a)}=0}$ and ${\mathrm{d}s^{(b)}=\mathrm{d}z^{(b)}/2}$. Hence, with Eq.~\eqref{eq:new-coordinates-and-momenta}, we have
\begin{equation}
\label{eq:action-differential}
\dd{S}=P_X^{(b)}\dd{X^{(b)}}+P_Y^{(b)}\dd{Y^{(b)}}+P_Z^{(b)}\dd{Z^{(b)}}-p_x^{(a)}\dd{x^{(a)}}-p_y^{(a)}\dd{y^{(a)}}-p_z^{(a)}\dd{z^{(a)}}.
\end{equation}
\end{widetext}
The right-hand side of Eq.~\eqref{eq:action-differential} is an exact differential (of the action for the trajectory between $a$ and $b$), and thus the map from ${(x,p_x,y,p_y,z,p_z)}$ on the fixed-$s$ plane to ${(X,P_X,Y,P_Y,Z,P_Z)}$ on the fixed-$\zeta$ plane is symplectic~\cite[\S47]{Arnold}. The same argument applies to the inverse transformation.

We now turn to symplectic integration with the Hamiltonian of Eq.~\eqref{eq:zeta-Hamiltonian}. The most natural split is ${K=K_1+K_2}$, where
\begin{subequations}\label{eq:split-Hamiltonian}
\begin{align}
\label{eq:drift-Hamiltonian}
K_1&=\frac{P_X^2+P_Y^2}{2(1+P_Z)},
\\
\label{eq:kick-Hamiltonian}
K_2&=2\phi.
\end{align}
\end{subequations}
The Hamiltonian $K_1$ represents free motion between fixed-$\zeta$ planes, i.e., a drift. The change in the coordinates for motion from $\zeta_1$ to $\zeta_2$ is
\begin{subequations}\label{eq:drift-flow}
\begin{align}
\Delta X&=\frac{P_X}{1+P_Z}\Delta\zeta,
\\
\Delta Y&=\frac{P_Y}{1+P_Z}\Delta\zeta,
\\
\Delta Z&=-\frac{P_X^2+P_Y^2}{2\qty(1+P_Z)^2}\Delta\zeta,
\end{align}
\end{subequations}
where ${\Delta\zeta=\zeta_2-\zeta_1}$. The Hamiltonian $K_2$ represents a kick. When $\phi$ is regarded as a function of $x$, $y$, $s$, and $t$, the change in momenta is
\begin{subequations}\label{eq:kick-flow}
\begin{align}
\label{eq:dpx}
\Delta P_X&=-2\int_{\zeta_1}^{\zeta_2}\partial_x\phi\dd{\zeta},
\\
\label{eq:dpy}
\Delta P_Y&=-2\int_{\zeta_1}^{\zeta_2}\partial_y\phi\dd{\zeta},
\\
\label{eq:dpz}
\Delta P_Z&=-\int_{\zeta_1}^{\zeta_2}(\partial_s\phi-\partial_t\phi)\dd{\zeta},
\end{align}
\end{subequations}
where the derivatives are evaluated at
\begin{equation}
(x,y,s,t)=\qty(X,Y,\zeta+\frac{Z}{2},\zeta-\frac{Z}{2}).
\end{equation}
Equations~\eqref{eq:drift-flow}~and~\eqref{eq:kick-flow} are analogous to the drift-kick split for magnetic multipoles. They can be combined to produce a second-order integrator using the Strang splitting~\cite{Strang} or extended to higher order using other splitting methods~\cite{Splitting}. The addition of radiation and semiclassical spin motion is also straightforward (for example, see Ref.~\cite{Devlin-SciBmad}). However, these methods are only practical if the derivatives in Eq.~\eqref{eq:kick-flow} can be evaluated efficiently for the chosen strong-beam distribution.

\emph{Beam-beam kicks for a Gaussian beam.} We will briefly discuss the evaluation of Eq.~\eqref{eq:kick-flow} for an ultrarelativistic Gaussian beam. The longitudinal extent of the strong beam's electromagnetic field is inversely proportional to $\gamma_s$ and can therefore be neglected in the ultrarelativistic limit. The potential can then be written in the form
\begin{equation}
\phi(x,y,s,t)=\varphi(x,y,s)\lambda(-s-t),
\end{equation}
where $\lambda$ is the longitudinal density and $\varphi$ is the potential of a two-dimensional slice whose dependence on $s$ is a quasistatic correction related to the hourglass effect~\cite{Kan}. In terms of our new variables, the argument of $\lambda$ is simply ${-2\zeta}$. For a Gaussian transverse distribution, the derivatives ${\partial_{x,y}\varphi}$ are given in terms of the Faddeeva function by the Bassetti-Erskine formula~\cite{BE}. The derivative ${\partial_s\varphi}$ can also be written in terms of the Faddeeva function~\cite{Hirata} and the derivative $\lambda'$ does not appear in Eq.~\eqref{eq:dpz} in the ultrarelativistic limit. Therefore, all terms in Eq.~\eqref{eq:kick-flow} can be computed efficiently using the Faddeeva function. This remains true in the presence of transverse coupling, as shown in Refs.~\cite{Rotated-BE,Coupling}. The only subtlety in Eq.~\eqref{eq:kick-flow} is the integration. Although the derivatives can be written as functions of $\zeta$ in terms of the Faddeeva function, their integral with respect to $\zeta$ does not have a simple form. However, in producing a second-order integrator (and also higher-order integrators built out of second-order stages), we only need to evaluate the integrals to second order in the step size. The midpoint rule would suffice, but it is more accurate to integrate the longitudinal density exactly and evaluate the remaining factors at the midpoint of the step. We consider the Gaussian longitudinal density
\begin{equation}
\label{eq:Gaussian-density}
\lambda(z)=\frac{1}{\sqrt{2\pi}\sigma_z}\exp(-\frac{z^2}{2\sigma_z^2}),
\end{equation}
which gives
\begin{equation}
\label{eq:lambda-integral}
\int_{\zeta_1}^{\zeta_2}\lambda(-2\zeta)\dd{\zeta}=\frac{1}{4}\qty[\erf\!\qty(\frac{\sqrt{2}\zeta_2}{\sigma_z})-\erf\!\qty(\frac{\sqrt{2}\zeta_1}{\sigma_z})].
\end{equation}

\emph{Reduction to a finite integration region.} There is one additional issue which must be addressed before our symplectic integrators can be used. As the strong-beam distribution is generally not bounded longitudinally, the beam-beam interaction extends to all ${s\in\mathbb{R}}$ (and hence all ${\zeta\in\mathbb{R}}$), including inside accelerator elements. However, to make the calculations tractable, we ignore the effect of external fields on the beam-beam interaction (except possibly an ideal detector solenoid). This approximation is valid when the distance from the interaction point (IP) to the next accelerator element is much larger than the length of both beams, which is usually the case. The infinite integration region introduces another problem, though: it cannot be split into a finite number of equal-length steps. One possible solution is to truncate the integration to the region ${\zeta\in[-n\sigma_z,n\sigma_z]}$, as when $n$ is sufficiently large, one expects the error introduced by this truncation to be negligible. However, to reduce this error, one must increase the size of the integration region, which means that the integration becomes coarser for a fixed number of steps. An additional issue is that the steps located at ${|\zeta| \gg \sigma_z}$ tend to introduce very little error because the potential is proportional to ${\lambda(-2\zeta)}$ and thus these steps are essentially drifts. Some of the kicks could therefore be regarded as wasted computation. Both of these problems are solved by a further change to the independent variable.

We will take a heuristic approach to choosing a new independent variable. As the kicks are proportional to $\lambda(-2\zeta)$, we assume that the error of an order-$p$ method scales as $\lambda(-2\zeta)h^{p+1}$ for a step of size ${h=\Delta\zeta}$ (of course, $\zeta$ changes during the step, but here $\zeta$ should be regarded as characteristic of the step, e.g., the midpoint). Then, for a new independent variable $u$, the error $\epsilon$ introduced by each step is approximately
\begin{equation}
\epsilon(\zeta)=\lambda(-2\zeta)\qty(\dv{\zeta}{u}\Delta u)^{p+1}.
\end{equation}
For uniform steps in $u$, this error is independent of $\zeta$ when ${(\dv*{u}{\zeta})^{p+1} \propto \lambda(-2\zeta)}$. The undetermined constant of proportionality corresponds to the choice of integration region for $u$. We choose $u\in(-1,1)$, which with Eq.~\eqref{eq:Gaussian-density}, gives
\begin{equation}
\label{eq:u}
u=\erf\!\qty(\sqrt{\frac{2}{p+1}}\frac{\zeta}{\sigma_z}).
\end{equation}
One can derive a new Hamiltonian with the independent variable $u$, but it is simpler to use Eqs.~\eqref{eq:drift-flow}~and~\eqref{eq:kick-flow} with $\zeta_1$ and $\zeta_2$ determined from $u_1$ and $u_2$ by inverting Eq.~\eqref{eq:u}. Of course, the inversion is only well-defined for $u\in(-1,1)$. Hence, the integration steps cannot leave the integration region. This restricts the splitting methods which can be used, notably excluding Yoshida's methods~\cite{Yoshida}.

\emph{Entrance and exit transformations.} For concreteness, we will give the maps which transform between fixed-$s$ and fixed-$\zeta$ planes in a drift space. Our beam-beam map is thin, i.e., we assume that the interaction takes place in a region $s\in[-s_1,s_2]$ surrounding the IP at $s=0$ and we insert drifts of length $-s_1$ and $-s_2$ at the beginning and end, respectively. The entire interaction is then given by a map applied at the IP. In the end, we would like to take the limit ${s_1,s_2\to\infty}$. 

Now, the entrance map, which we combine with the first drift of the drift-kick sequence, consists of a drift by ${\Delta s=-s_1}$, a drift from ${s=-s_1}$ to ${u=-1}$, and finally a drift by $\Delta u_1$. The resulting map is
\begin{subequations}\label{eq:first-drift}
\begin{align}
\label{eq:first-drift-x}
X&=x+\frac{p_x}{1+p_z+p_\parallel}L_1,
\\
\label{eq:first-drift-y}
Y&=y+\frac{p_y}{1+p_z+p_\parallel}L_1,
\\
\label{eq:first-drift-z}
Z&=z-\frac{p_x^2+p_y^2}{(1+p_z+p_\parallel)^2}L_1,
\\
\label{eq:first-drift-pz}
P_Z&=\frac{p_z+p_\parallel-1}{2}.
\end{align}
\end{subequations}
where the transverse momenta are unchanged and 
\begin{subequations}
\begin{align}
p_\parallel&=\sqrt{(1+p_z)^2-p_x^2-p_y^2},
\\
L_1&=z+\sigma_z\sqrt{2(p+1)}\erf^{-1}(\Delta u_1-1).
\end{align}
\end{subequations}
Similarly, the exit map, which we combine with the final drift, consists of a drift by $\Delta u_2$, a drift from ${u=1}$ to ${s=s_2}$, and finally a drift by ${\Delta s=-s_2}$. The resulting map is
\begin{subequations}\label{eq:final-drift}
\begin{align}
\label{eq:final-drift-x}
x&=X-\frac{P_X}{2P_\parallel}L_2,
\\
\label{eq:final-drift-y}
y&=Y-\frac{P_Y}{2P_\parallel}L_2,
\\
\label{eq:final-drift-z}
z&=Z+\frac{P_X^2+P_Y^2}{4P_\parallel(1+P_Z)}L_2,
\\
\label{eq:final-drift-pz}
p_z&=P_Z+\frac{P_X^2+P_Y^2}{4(1+P_Z)}.
\end{align}
\end{subequations}
where the transverse momenta are again unchanged and
\begin{subequations}
\begin{align}
P_\parallel&=1+P_Z-\frac{P_X^2+P_Y^2}{4(1+P_Z)},
\\
L_2&=Z+\sigma_z\sqrt{2(p+1)}\erf^{-1}(1-\Delta u_2).
\end{align}
\end{subequations}
These maps are independent of $s_1$ and $s_2$, so the limit ${s_1,s_2\to\infty}$ presents no issue. They are also symplectic, as we earlier argued they must be. Two further extensions are also possible. First, to include a crossing angle, one simply has to rotate the coordinate system so that the strong beam moves along the $s$-axis. Second, one can derive maps analogous to Eqs.~\eqref{eq:first-drift}~and~\eqref{eq:final-drift} with the drifts replaced by ideal solenoids (for a field aligned with the strong-beam axis).

\begin{figure}
\centering
\includegraphics[width=\columnwidth]{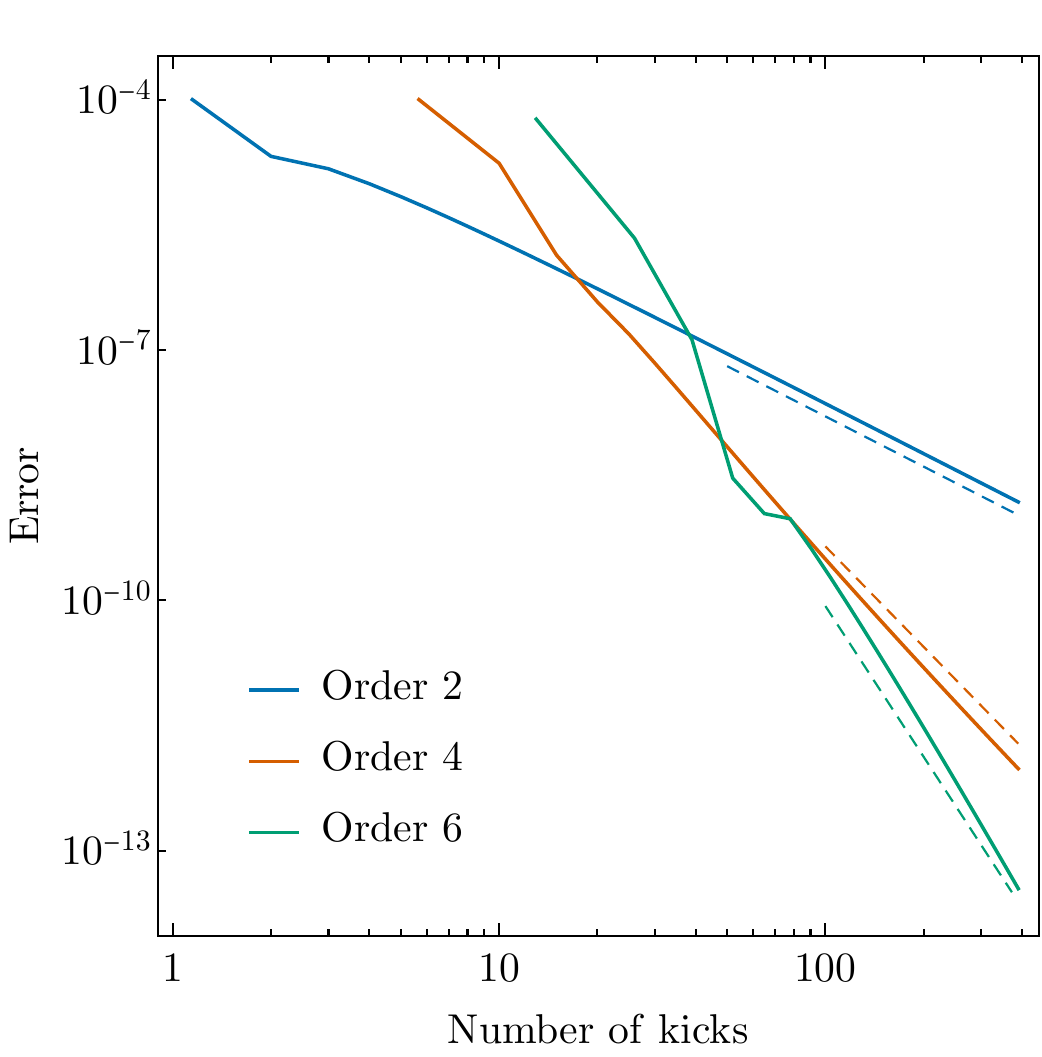}
\caption{\label{fig:plot}Convergence of symplectic integrators. The error is defined as the deviation in norm of the phase-space vector from a 30-step eighth-order result and the dashed lines indicate the expected slope corresponding to each order.}
\end{figure}

As a proof of principle, we implemented these integrators into \textsc{SciBmad}~\cite{SciBmad} which uses the (five-stage) fourth-order method of Suzuki~\cite{Suzuki} and the (13-stage) sixth- and (21-stage) eighth-order methods of Sofroniou and Spaletta~\cite{Sofroniou-Spaletta}. These methods do not involve steps outside of the integration region, as required. We present results for the simple case of an uncoupled strong beam without a crossing angle or detector solenoid. The beam parameters were taken from Table~II of Ref.~\cite{Xu} with the 275 GeV proton beam acting as the weak beam and the 10 GeV electron beam acting as the strong beam. The protons started with $1\sigma$ horizontal and vertical offsets, and the intensity of the electron beam was increased by a factor of 100 for illustrative purposes. The results are shown in Fig.~\ref{fig:plot}. An identical simulation was performed in \textsc{Bmad} and the results agreed to at least five significant figures, which is reasonable given that the models are slightly different~\cite{Bmad}.

\emph{Connection to the synchro-beam mapping.} 
Like our integrators, the synchro-beam mapping is a thin map applied at the IP. We will now describe this map. First, the strong beam is separated into longitudinal slices (for simplicity, we focus on a single slice with position $z_\star$). Then, the particle is drifted from the IP at ${s=0}$ to the collision point at ${s=(z-z_\star)/2}$. The length of this drift depends on $z$ and thus the map must be ``symplectified" by adding a change to $p_z$. Next, the electromagnetic interaction with the slice is represented by a kick at the collision point. Finally, the particle is drifted back to the IP. Again, this drift is accompanied by a change in $p_z$. It turns out that these changes in $p_z$, which were introduced \emph{ad hoc} for the synchro-beam mapping, are explained by our formalism.

In Ref.~\cite{Hirata}, the drift which changes $p_z$ is called a virtual drift. The qualifier ``virtual" is included because the particle energy cannot change in a drift and thus the change in $p_z$ is peculiar. However, Eq.~\eqref{eq:new-momenta} reveals that the change in $p_z$ is not only necessary for symplecticity but is \emph{physically correct}. To see this, note that the usual drift map only applies when $s$ is the independent variable, while the virtual drift involves a change in independent variable from $s$ to ${\zeta=s-z/2}$. The usual drift map is therefore not applicable and the momentum conjugate to $z$ changes. In fact, the transformation to the new $p_z$ exactly matches the change in $p_z$ of the virtual drift. Of course, the change in the definition of $p_z$ when drifting to the collision point is reverted when drifting back to the IP. The fact that the synchro-beam mapping does not retain $s$ as its independent variable also explains why its drift-kick split is permissible: it (tacitly) uses the Hamiltonian of Eq.~\eqref{eq:zeta-Hamiltonian} rather than that of Eq.~\eqref{eq:s-Hamiltonian}.

As a final remark, we state the conditions under which the synchro-beam mapping can be derived from our integrators. First, the longitudinal density must be replaced by a series of delta functions representing the slices of the strong beam (slicing caps the order at two because higher-order schemes require backwards drifts~\cite{Coefficients}). Second, the drift part of the Hamiltonian [Eq.~\eqref{eq:drift-Hamiltonian}] is replaced by its paraxial (and non-chromatic) approximation with ${1+P_Z \to 1}$. Finally, because the potential is now represented by a series of delta functions, the exact flow of the Hamiltonian in Eq.~\eqref{eq:zeta-Hamiltonian} is known (and matches the synchro-beam mapping). In total, apart from the approximations leading to our integrators, the only additional approximation present in the synchro-beam mapping is the approximate drift. We should note, however, that the synchro-beam mapping has previously been extended to use more accurate drift models~\cite{Xu}.

\emph{Summary.} We have demonstrated that the weak-strong beam-beam problem is amenable to explicit symplectic integration after a change of independent variable. The advantage of such a formulation is that the scaling of the error with the number of steps (slices) is clear and can be improved with more intricate splitting methods. Additionally, one can use established techniques to include radiation and semiclassical spin motion. We have additionally shown that our methods are closely related to the synchro-beam mapping and used this connection to explain some unique features of the latter.

\emph{Acknowledgments.} The authors acknowledge many helpful discussions with \'E.~Forest, D.~Xu, Y.-K.~Kan, M.~Blaskiewicz, M.~G.~Signorelli, and D.~Sagan. This work was supported by the U.S. Department of Energy under award number DE-SC0012704. The work of J.~P.~D. was additionally supported by the U.S. Department of Energy, Office of Science, High Energy Physics, under award number DE-SC0024907, the Tigner Traineeships in Accelerator Science program.

\bibliography{refs.bib}

@book{Yellow,
  title = {Beam Dynamics},
  subtitle = {A New Attitude and Framework},
  author = {Forest, {\'E}},
  year = {1998},
  ISBN = {978-9057025587},
  publisher = {Harwood Academic Publishers}
}

@article{Hirata,
  title = {A symplectic beam-beam interaction with energy change},
  author = {Hirata, K. and Moshammer, H. and Ruggiero, F.},
  journal = {Part. Accel.},
  year = {1993},
  volume = {40},
  pages = {205--228},
  url = {https://cds.cern.ch/record/243013/files/p205.pdf}
}

@article{Xu,
  title = {Enhanced beam-beam modeling to include longitudinal variation during weak-strong simulation},
  author = {Xu, D. and Morozov, V. S. and Sagan, D. and Hao, Y. and Luo, Y.},
  journal = {Phys. Rev. Accel. Beams},
  volume = {27},
  pages = {061002},
  year = {2024},
  doi = {10.1103/PhysRevAccelBeams.27.061002},
}

@article{Struckmeier,
  author = {Struckmeier, J.},
  title = {Hamiltonian dynamics on the symplectic extended phase
space for autonomous and non-autonomous systems},
  journal = {J. Phys. A: Math. Gen.},
  volume = {38},
  year = {2005},
  pages = {1257--1278},
  doi = {10.1088/0305-4470/38/6/006}
}

@inproceedings{SciBmad,
  author = {Signorelli, M. G. and Devlin, J. P. and Hoffstaetter, G. H. and Sagan, D.},
  title = {{SciBmad}: A differentiable, {GPU}-parallelized software library for particle accelerator design, nonlinear analysis, and machine learning},
  booktitle = {Proceedings of the 17th International
  Particle Accelerator Conference, IPAC'26, Deauville, France},
  pages = {4737-4740},
  publisher = {JACoW Publishing, Geneva, Switzerland},
  year = {2026},
  doi = {10.18429/JACoW-IPAC2026-THP5325}
}

@inproceedings{Devlin-SciBmad,
  author = {J. P. Devlin and M. G. Signorelli and G. H. Hoffstaetter and D. Sagan},
  title = {Differentiable, {CPU}-/{GPU}-Parallelized, Symplectic Spin-Orbit tracking in {SciBmad}},
  booktitle = {Proceedings of the 17th International
  Particle Accelerator Conference, IPAC'26, Deauville, France},
  pages = {5034-5037},
  publisher = {JACoW Publishing, Geneva, Switzerland},
  year = {2026},
  doi = {10.18429/JACoW-IPAC2026-THP5302}
}

@book{LL-Mechanics,
  author = {Landau, L. D. and Lifshitz, E. M.},
  title = {Mechanics},
  publisher = {Butterworth-Heinemann},
  year= {1976},
  edition = {3},
  isbn = {978-0750628969}
}

@techreport{BE,
  author = {Bassetti, M. and Erskine, G. A.},
  title = {Closed expression for the electrical field of a two-dimensional Gaussian charge},
  institution = {CERN},
  year = {1980},
  number = {CERN-ISR-TH/80-06}
}

@techreport{Rotated-BE,
  author = {Ziemann, V.},
  title = {Beyond Bassetti and Erskine: beam-beam deflections for non-Gaussian beams},
  institution = {SLAC National Accelerator Laboratory},
  year = {1991},
  number = {SLAC-PUB-5582},
  url = {https://slac.stanford.edu/pubs/slacpubs/5500/slac-pub-5582.pdf}
}

@misc{Kan,
  title = {On the Electromagnetic Field of a Focusing Charged Particle Beam and Its Two-Dimensional Approximation},
  author = {Kan, Y.-K. and Qiang, J.},
  year = {2024},
  howpublished = {arXiv:2409.13965 [physics.acc-ph]},
  note = {Also published as Tech. Rep. EIC-ADD-TN-109 (Brookhaven National Laboratory, 2024)}
}

@book{Wolski,
  author = {Wolski, A.},
  title = {Beam Dynamics in High Energy Particle Accelerators},
  isbn = {978-1-78326-277-9},
  year = {2014},
  edition = {1},
  publisher = {Imperial College Press}
}

@article{Suzuki,
  title = {Fractal decomposition of exponential operators with applications to many-body theories and {M}onte {C}arlo simulations},
  author = {Suzuki, M.},
  year = {1990},
  journal = {Phys. Lett. A},
  volume = {146},
  pages = {319--323},
  doi = {10.1016/0375-9601(90)90962-N} 
}

@article{Sofroniou-Spaletta,
  author = {Sofroniou, M. and Spaletta, G.},
  title = {Derivation of symmetric composition constants for symmetric integrators},
  journal = {Optim. Method. Softw.},
  volume = {20},
  pages = {597--613},
  year = {2005},
  doi = {10.1080/10556780500140664}
}

@article{Yoshida,
  title = {Construction of higher order symplectic integrators},
  author = {Yoshida, H.},
  year = {1990},
  journal = {Phys. Lett. A},
  volume = {150},
  pages = {262--268},
  doi = {10.1016/0375-9601(90)90092-3}
}

@book{Chao,
  title = {Special Topics in Accelerator Physics},
  author = {Chao, A. W.},
  year = {2022},
  publisher = {World Scientific Publishing},
  isbn = {9789811253492}
}

@article{Implicit,
  title = {Application of the {Yoshida-Ruth} techniques to implicit integration and multi-map explicit integration},
  journal = {Phys. Lett. A},
  volume = {158},
  pages = {99--101},
  year = {1991},
  doi = {10.1016/0375-9601(91)90907-P},
  author = {Forest, {\'E} and Bengtsson, J. and Reusch, M. F.},
}

@book{Arnold,
  author = {Arnold, V. I.},
  title = {Mathematical Methods of Classical Mechanics},
  edition = {2},
  year = {1989},
  publisher = {Springer},
  isbn = {978-0387968902}
}

@article{Coupling,
  title = {Six-dimensional beam-beam kick including coupled motion},
  author = {Leunissen, L. H. A. and Schmidt, F. and Ripken, G.},
  journal = {Phys. Rev. ST Accel. Beams},
  volume = {3},
  pages = {124002},
  year = {2000},
  doi = {10.1103/PhysRevSTAB.3.124002},
}

@article{Strang,
  title = {On the construction and comparison of difference schemes},
  author = {Strang, G.},
  year = {1968},
  journal = {SIAM J. Numer. Anal.},
  volume = {5},
  pages = {506--517},
  doi = {10.1137/0705041}
}

@article{Splitting,
  title = {Splitting methods for differential equations},
  author = {Blanes, S. and Casas, F. and Murua, A.},
  year = {2024},
  journal = {Acta Numer.},
  volume = {33},
  pages = {1--161},
  doi = {10.1017/S0962492923000077}
}

@article{Bmad,
  title = {Bmad: A relativistic charged particle simulation library},
  journal = {Nucl. Instrum. Methods Phys. Res. A},
  volume = {558},
  pages = {356--359},
  year = {2006},
  doi = {https://doi.org/10.1016/j.nima.2005.11.001},
  author = {Sagan, D.},
}

@article{Coefficients,
  title = {On the necessity of negative coefficients for operator splitting schemes of order higher than two},
  journal = {	Appl. Numer. Math.},
  volume = {54},
  pages = {23--37},
  year = {2005},
  doi = {10.1016/j.apnum.2004.10.005},
  author = {Blanes, S. and Casas, F.},
}

@article{Miller,
  title = {Light front quantization—A technique for relativistic and realistic nuclear physics},
  journal = {Prog. Part. Nucl. Phys.},
  volume = {45},
  pages = {83--155},
  year = {2000},
  doi = {10.1016/S0146-6410(00)00103-4},
  author = {Miller, G. A.},
}

@article{Dirac,
  title = {Forms of Relativistic Dynamics},
  author = {Dirac, P. A. M.},
  journal = {Rev. Mod. Phys.},
  volume = {21},
  pages = {392--399},
  year = {1949},
  doi = {10.1103/RevModPhys.21.392},
}

\end{document}